\documentclass[aps,prd,reprint,superscriptaddress,amsmath,amssymb,nofootinbib,floatfix,longbibliography]{revtex4-2}
\usepackage[T1]{fontenc}
\usepackage{lmodern}
\usepackage{slashed,graphicx,booktabs,microtype,tikz}
\usetikzlibrary{decorations.pathmorphing,decorations.markings}
\usepackage[hidelinks]{hyperref}
\hypersetup{pdftitle={High-energy xenon recoils from thermal Majorana dark matter in the muon portal}}
\newcommand{\dd}{\mathrm d}
\newcommand{\GeV}{\,\mathrm{GeV}}
\newcommand{\TeV}{\,\mathrm{TeV}}
\newcommand{\keV}{\,\mathrm{keV}}
\newcommand{\MeV}{\,\mathrm{MeV}}
\newcommand{\kms}{\,\mathrm{km\,s^{-1}}}
\newcommand{\hc}{\mathrm{h.c.}}

\begin{document}
\title{High-energy xenon recoils from thermal Majorana dark matter in the muon portal}
\affiliation{Department of Physics, Henan Normal University, Xinxiang 453007, China}
\author{Da Huang}
\affiliation{National Astronomical Observatories, Chinese Academy of Sciences, Beijing 100012, China}
\affiliation{School of Fundamental Physics and Mathematical Sciences, Hangzhou Institute for Advanced Study, UCAS, Hangzhou 310024, China}
\affiliation{University of Chinese Academy of Sciences, Beijing 100049, China}
\author{Jia-Jun Wu}
\email[Contact author: ]{wujiajun@htu.edu.cn}
\affiliation{Department of Physics, Henan Normal University, Xinxiang 453007, China}
\author{Chao-Qiang Geng}
\affiliation{School of Fundamental Physics and Mathematical Sciences, Hangzhou Institute for Advanced Study, UCAS, Hangzhou 310024, China}

\begin{abstract}
The LUX-ZEPLIN experiment has reported a nuclear recoil candidate at 248 keV. We show that thermal Majorana dark matter coupled to muons can account for it while producing very few recoils at low energies. Two Majorana fermions interact with the photon through loops of a muon and a charged scalar. They couple to muons with equal strength and form a pseudo-Dirac state, so that an approximate dark charge protects their small mass splitting of about 300 keV. Elastic scattering through one photon is weak, because a Majorana fermion has only an anapole moment. The transition to the heavier fermion has a charge radius that couples to the whole nucleus, and the energy it requires shifts the recoils to high energies. A scalar close in mass to the dark matter enhances the transition, which compensates for the small number of sufficiently fast halo particles. We find that two-photon exchange dominates elastic scattering {if the charged scalar is heavier than the dark matter by less than about 2 GeV}, and that its interplay with the transition determines the viable mass gaps. With the coupling fixed by the relic abundance and the nuclear charge distribution measured in electron scattering, the model accounts for the candidate at all dark matter masses considered, from 0.5 to 5 TeV. The recoils from the transition are expected mainly between 100 and 300 keV, a pattern that larger xenon exposures can test.
\end{abstract}
\maketitle

\section{Introduction}\label{sec:introduction}

Searches for dark matter (DM) with liquid xenon are most sensitive to nuclear recoils of a few keV to a few tens of keV. Higher recoil energies test inelastic transitions~\cite{Bramante:2016rdh} and interactions that are suppressed at small momentum transfer~\cite{LZ:2023lvz}. In an analysis that extends to about $270\keV$, the LUX-ZEPLIN (LZ) Collaboration has found one event at a reconstructed energy of $248\pm23_{\rm stat}\pm23_{\rm sys}\keV$, in a region where almost no background is expected~\cite{LZ}. The global significance is $2.6\sigma$, and more data are needed to establish the origin of the event. If it is due to DM, its energy already says a lot about the underlying interaction. The rate of ordinary spin-independent scattering falls steeply with the recoil energy, because fast halo particles are rare and because the nucleus responds less coherently at large momentum transfer. For a $1\TeV$ particle, normalizing this signal to one expected event at 215--300 keV gives about a thousand recoils at 5.4--55 keV~\cite{DiMauro}, where xenon experiments see no significant excess~\cite{LZlow,XENONnT,PandaX}.

Inelastic scattering, in which the DM particle turns into a slightly heavier state, suppresses such low-energy recoils for sufficiently large mass splittings~\cite{TuckerSmith}. The collision has to supply the mass splitting in addition to the recoil energy, which is impossible at small momentum transfer, and a splitting of about 300 keV places the recoils in the energy range of the LZ candidate~\cite{DiMauro}. This mechanism has been applied to transitions within electroweak multiplets~\cite{Fan:2026kxx,Freese:2026sga,Langhoff:2026ujr,Wu:2026nhi,DuWangHiggsino,LiWangHiggsino,Wang:2026ytg,LZMa,Nomura:2026qyq,Smirnov:2026aqk,Chatterjee:2026scv,Cheung:2026byg,Kotlarski:2026pep} and to transitions induced by new mediators, mixing or higher-dimensional operators~\cite{Lian:2026SneutrinoLZ,Okada:2026eol,Du:2026lpa,Bandyopadhyay:2026gjw,Borah:2026zwf,Yuan:2026djt,Zhu:2026dag,Lee:2026jxl,ChoudhuryThermal,LengRadion}.\footnote{Other interpretations of the event invoke elastic scattering with momentum or spin dependence~\cite{Unwin:2026rdp,Elahi:2026vlm,BeraAnapole}, de-excitation~\cite{JodlowskiLu,deLima:2026shq,Baer:2026fpy,Roy:2026ExothermicHiggsPortal,Voronchikhin:2026lz}, absorption~\cite{Lou:2026idn}, boosted DM~\cite{Liang:2026coz,Alhazmi:2026efz,Heikinheimo:2026kwp} or upscattering of atmospheric neutrinos~\cite{Jeesun:2026vzo}.} It requires an interaction that combines two rather different properties. The transition must be strong, because only the fastest particles of the Galactic halo carry enough energy to excite the heavier state~\cite{McCabe:2026crm}. At the same time elastic scattering, which has no such threshold and to which the entire halo contributes, must be very weak.

Majorana fermions that couple to the photon are well suited for this purpose. A Majorana fermion possesses neither a charge radius nor a magnetic moment, and its only diagonal one-photon form factor is the anapole moment~\cite{Kayser:1982br,Nieves:1981zt,HoScherrer,IbarraAnapole,Ibarra:2024mpq}, whose coupling to the nuclear charge is suppressed by the DM velocity. A transition between two different Majorana fermions is not restricted in this way. It can have a magnetic moment~\cite{Chang:2010en,Weiner:2012cb} or a charge radius, which couples to the charge of the whole nucleus without velocity suppression. In lepton-portal models, where the DM couples to a charged lepton and a charged scalar~\cite{BaiBerger,GarnyReview,Herrero-Garcia:2018koq,PandaXLepton}, these interactions arise at one loop (see also Ref.~\cite{KoppNiro}), and they are enhanced if the scalar is close in mass to the DM~\cite{KoppMichaelsSmirnov,IbarraWild,Sandick}. Two nearly degenerate Majorana fermions of this kind were studied in Ref.~\cite{SchmidtSchwetzToma}, in which the authors computed inelastic scattering for splittings up to 120 keV and noted that it is controlled by the same combination of couplings as the coannihilation of the two states in the early Universe. In Refs.~\cite{GHT,Chiang:2014xra} the transition was considered in connection with an X-ray line. Photon exchange has also been proposed as the origin of the LZ candidate in other dark sectors~\cite{He,Asadi:2026iot,YinBino,WangALP,BeraAnapole,JodlowskiLu}, including a leptophilic model with a scalar and a vector state that was studied in parallel to this work~\cite{Biondini}.

Elastic scattering also proceeds through the exchange of two photons. A neutral particle with a cloud of charges is polarizable, and the resulting interaction with the nucleus is coherent and not suppressed by the velocity~\cite{Pospelov:2000bq,Weiner:2012cb,Weiner:2012gm,Frandsen:2012db,Ovanesyan:2014fha}. It is the leading interaction with nuclei for real scalar DM in the lepton portal~\cite{Kawamura:2020qxo,Biondini:2026dpm} and for leptophilic DM with a neutral scalar mediator~\cite{Garani:2021ysl}. For Majorana DM the polarizabilities are known~\cite{Latimer:2016kdg}, but the anapole moment, which corresponds to an operator of lower dimension, has generally been taken as the dominant interaction with nuclei~\cite{Chang:2014tea,Ovanesyan:2014fha,Kavanagh:2018xeh,Adams:2026anapole}. We show that two-photon exchange is the larger effect in xenon {if the scalar is heavier than the DM by less than about $2\GeV$}, which is just where the transition is strongest. The interplay of the two processes determines how close in mass the scalar can be to the DM and how many high-energy recoils can be expected.

In this paper we show that two Majorana fermions in the muon portal can produce the LZ candidate as a thermal relic and leave the low-energy range almost empty. We consider fermions that couple with equal strength. They form a {pseudo-Dirac state}, and an approximate dark charge protects the small splitting between them. Two mass differences then play distinct roles. The splitting between the dark fermions determines the energy of the recoils, while the mass gap between the scalar and the DM determines how strongly the DM couples to the photon. A single Yukawa coupling sets the relic abundance, nuclear scattering and annihilation in the Sun, so that {the model is highly predictive}. The kinematics of the transition favors DM much heavier than the xenon nucleus, and we find solutions for masses from 0.5 to $5\TeV$. We determine how the recoils are distributed over energy, which is the key to distinguishing candidate interpretations~\cite{DiMauro,Su:2026rwz,Fan:2026hzw,Palmisano:2026kuj,Delepine:2026ith,Rodd,Dent:2026bji}. Since the transition couples to the nuclear charge, we can rely on the charge distribution of xenon measured in elastic electron scattering, which covers the momentum transfer of the candidate~\cite{SCRIT}. The solutions are also confronted with solar neutrinos~\cite{PospelovRamani,SolarLZ,Bose:2026ndd,Qi:2026vyp,Nguyen:2026lui,FreeseIce} and with collider searches for the charged scalar~\cite{ATLAS:2019lng,ATLASsoft}.

The paper is organized as follows. In Sec.~\ref{sec:model} we introduce the model, explain why excitation is strong and elastic scattering weak, and derive the thermal coupling. Section~\ref{sec:recoils} turns to the explanation of the LZ candidate. {We shall discuss the kinematics and the expected event numbers, as well as the roles of the fermion mass splitting and the scalar mass gap. In Sec.~\ref{sec:tests} we consider the experimental constraints from solar neutrinos and the charged scalar. By combining all limits, we explore the viable parameter space of the model.} Finally, we conclude our discussion in Sec.~\ref{sec:conclusion}.

\section{Majorana dark matter in the muon portal}\label{sec:model}

\subsection{Particles and interactions}\label{sec:lagrangian}

We extend the Standard Model by two Majorana fermions $\chi_1$ and $\chi_2$ without gauge interactions and by a charged scalar $\eta^+$, an $SU(2)_L$ singlet with hypercharge one. The new fields are odd under a $Z_2$ symmetry, so that the lightest of them is stable, and they couple to the Standard Model through the right-handed muon,
\begin{equation}
 \mathcal L\supset-\left(h_1^*\,\bar\chi_1+h_2^*\,\bar\chi_2\right)P_R\,\mu\,\eta^+ +\hc,
 \label{eq:yukawa}
\end{equation}
with $P_R=(1+\gamma^5)/2$. The lightest odd particle, $\chi_1$, constitutes the DM. If $\eta^-$ is assigned muon number, the interaction conserves every lepton flavor, and couplings to the other leptons are not generated by loops. Models in which a selection rule singles out one flavor have been constructed in Ref.~\cite{Kawamura:2026zae}. The symmetries also allow a coupling of $\eta^+$ to the Higgs field~\cite{Liu:2021mhn}, which we assume to be negligible.

Besides the DM mass $m$, the spectrum is described by two much smaller mass differences,
\begin{equation}
 m_{\chi_1}=m,\; m_{\chi_2}=m+\delta,\; m_\eta=m+\Delta_\eta,\; 0<\delta<\Delta_\eta.
 \label{eq:masses}
\end{equation}
The splitting $\delta$ of a few hundred keV is the energy needed to excite $\chi_1$ to $\chi_2$ in a collision. The scalar mass gap $\Delta_\eta$, which we vary from 40 MeV to $14\GeV$, sets the strength of the photon couplings.

A rephasing of $\eta^+$ makes $h_1$ real, so that only the relative phase of the two couplings is physical. If $CP$ is conserved, $h_2$ is then real or imaginary, depending on whether the two fermions have equal or opposite $CP$ parities. In the present work, we shall consider opposite $CP$ parities for these two fermions, which maximize the transition charge radius for fixed coupling magnitudes~\cite{SchmidtSchwetzToma,GHT}. We also assume the coupling strengths to be equal, with
\begin{equation}
 h_1=g,\qquad h_2=i\,g,\qquad g>0 .
 \label{eq:phase}
\end{equation}
In fact, such a choice of Yukawa couplings can be easily understood by noting that, when $\delta=0$,  the two Majorana fermions can combine into a Dirac fermion $\Psi=(\chi_1+i\chi_2)/\sqrt2$. The Yukawa interaction in Eq.~\eqref{eq:yukawa} can be transformed into  $-\sqrt2\,g\,\bar\Psi P_R\,\mu\,\eta^+$, which conserves a dark charge carried by $\Psi$ and $\eta^+$. The relevant currents associated with $\Psi$ read in terms of the Majorana fields $\chi_{1,2}$ as
\begin{equation}
\begin{aligned}
 \bar\Psi\gamma^\lambda\Psi&=i\,\bar\chi_1\gamma^\lambda\chi_2,\\
 \bar\Psi\gamma^\lambda\gamma^5\Psi&=\tfrac12\left(\bar\chi_1\gamma^\lambda\gamma^5\chi_1+\bar\chi_2\gamma^\lambda\gamma^5\chi_2\right).
\end{aligned}
 \label{eq:currents}
\end{equation}
The vector current connects only different states and the axial-vector current only equal ones. As soon as the two states are split, the coherent scattering of a Dirac fermion from the nuclear charge turns into an inelastic process, so that our model achieves pseudo-Dirac DM~\cite{TuckerSmith,Hsieh:2007wq,DeSimone:2010tf}.

The dark charge also explains why the splitting can be so small. If $\delta$ is the only source of its violation, loop corrections to the splitting are proportional to $\delta$ itself. However, the symmetry does not constrain the scalar mass gap, which remains a free parameter of our model.

\subsection{Excitation and elastic scattering through one photon}\label{sec:photon}

A single photon couples to the dark fermions through the loops of Fig.~\ref{fig:diagrams}(a) and (b). For an incoming photon momentum $q$ the elastic and transition vertices are
\begin{equation}
\begin{aligned}
 \Gamma^\lambda_{11}&=a_{11}\left(q^2\gamma^\lambda-q^\lambda\slashed q\right)\gamma^5,\\
 \Gamma^\lambda_{12}&=b_{12}\left(q^2\gamma^\lambda-q^\lambda\slashed q\right)+\mu_{12}\,i\sigma^{\lambda\nu}q_\nu .
\end{aligned}
\label{eq:vertices}
\end{equation}
Elastic scattering is described by the anapole moment $a_{11}$, whereas excitation involves the transition charge radius $b_{12}$ and the transition magnetic moment $\mu_{12}$. The factor $q^2$ that accompanies $a_{11}$ and $b_{12}$ cancels the photon propagator, so that both act as contact interactions with the electromagnetic current of the nucleus. The charge radius corresponds to the effective operator $i\bar\chi_2\gamma^\mu\chi_1\,\partial^\nu F_{\nu\mu}$. A transition of this kind, induced by the imaginary part of $h_1h_2^*$, was considered in Ref.~\cite{GHT}. The magnetic moment makes a smaller contribution to DM-nucleus scattering but allows the decay $\chi_2\to\chi_1\gamma$. The lifetime of $\chi_2$ is of the order of a millisecond in the benchmark models discussed below, so that the excited particle leaves the detector before it decays.

\tikzset{fd/.style={line width=.7pt,font=\small},
  scalar/.style={dash pattern=on 3.2pt off 2pt},
  photon/.style={decorate,decoration={snake,amplitude=1.15pt,segment length=5pt}},
  dot/.style={circle,fill=black,inner sep=0pt,minimum size=2.8pt},
  nuc/.style={circle,draw,fill=black!18,inner sep=0pt,minimum size=13pt,font=\footnotesize}}
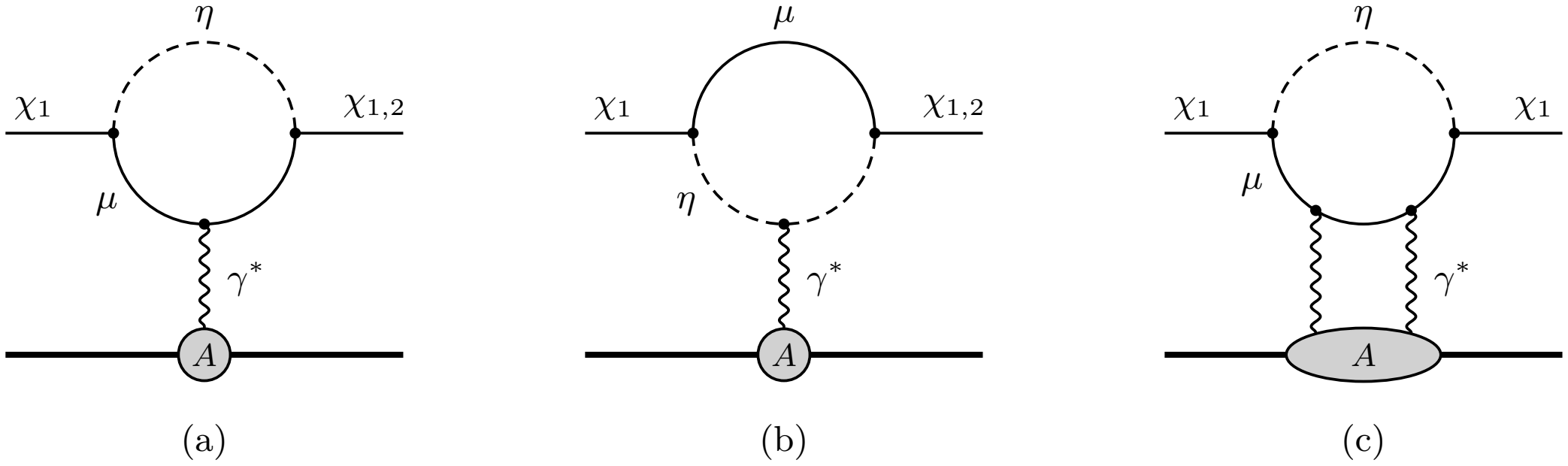
\begin{figure*}[t]
\centering
\begin{tikzpicture}[fd]
\begin{scope}
 \draw (-1.75,0)--(-.8,0) (.8,0)--(1.75,0);
 \draw[scalar] (-.8,0) arc (180:0:.8); \draw (-.8,0) arc (180:360:.8);
 \draw[photon] (0,-.8)--(0,-1.75); \draw[line width=1.5pt] (-1.75,-1.95)--(1.75,-1.95); \node[nuc] at (0,-1.95) {$A$};
 \node[dot] at (-.8,0) {}; \node[dot] at (.8,0) {}; \node[dot] at (0,-.8) {};
 \node[above] at (0,.8) {$\eta$}; \node at (-.86,-.62) {$\mu$}; \node[above] at (-1.5,0) {$\chi_1$}; \node[above] at (1.5,0) {$\chi_{1,2}$}; \node[right] at (.08,-1.28) {$\gamma^*$};
 \node at (0,-2.72) {(a)};
\end{scope}
\begin{scope}[xshift=5.1cm]
 \draw (-1.75,0)--(-.8,0) (.8,0)--(1.75,0);
 \draw (-.8,0) arc (180:0:.8); \draw[scalar] (-.8,0) arc (180:360:.8);
 \draw[photon] (0,-.8)--(0,-1.75); \draw[line width=1.5pt] (-1.75,-1.95)--(1.75,-1.95); \node[nuc] at (0,-1.95) {$A$};
 \node[dot] at (-.8,0) {}; \node[dot] at (.8,0) {}; \node[dot] at (0,-.8) {};
 \node[above] at (0,.8) {$\mu$}; \node at (-.86,-.62) {$\eta$}; \node[above] at (-1.5,0) {$\chi_1$}; \node[above] at (1.5,0) {$\chi_{1,2}$}; \node[right] at (.08,-1.28) {$\gamma^*$};
 \node at (0,-2.72) {(b)};
\end{scope}
\begin{scope}[xshift=10.2cm]
 \draw (-1.75,0)--(-.8,0) (.8,0)--(1.75,0);
 \draw[scalar] (-.8,0) arc (180:0:.8); \draw (-.8,0) arc (180:360:.8);
 \draw[photon] (-.42,-.68)--(-.42,-1.80); \draw[photon] (.42,-.68)--(.42,-1.80);
 \draw[line width=1.5pt] (-1.75,-1.95)--(1.75,-1.95); \filldraw[fill=black!18] (0,-1.95) ellipse (.68 and .235); \node[font=\footnotesize] at (0,-1.95) {$A$};
 \node[dot] at (-.8,0) {}; \node[dot] at (.8,0) {}; \node[dot] at (-.42,-.68) {}; \node[dot] at (.42,-.68) {};
 \node[above] at (0,.8) {$\eta$}; \node at (-.98,-.45) {$\mu$}; \node[above] at (-1.5,0) {$\chi_1$}; \node[above] at (1.5,0) {$\chi_1$}; \node[right] at (.50,-1.28) {$\gamma^*$};
 \node at (0,-2.72) {(c)};
\end{scope}
\end{tikzpicture}
\caption{Interactions of the dark fermions with a nucleus $A$ at one loop. Panels (a) and (b) show the exchange of one photon, which gives rise to elastic scattering and to the transitions. Panel (c) shows a representative diagram for two-photon exchange, which contributes only to elastic scattering. Diagrams involving the charge-conjugate loops, the crossed diagram and photons that couple to the scalar in (c) are not shown.}
\label{fig:diagrams}
\end{figure*}

The two contact interactions act very differently on a nucleus. Consider a DM particle that scatters with the speed $v$ from a nucleus of mass $m_A$ and transfers the momentum $Q=\sqrt{2m_AE_R}$, where $E_R$ is the recoil energy. At small and moderate momentum transfer the dominant interaction is with the nuclear charge, and to leading order in the velocity the cross sections for excitation and for elastic scattering are
\begin{equation}
\begin{aligned}
 \frac{\dd\sigma_{\rm in}}{\dd E_R}&\simeq\frac{m_A}{2\pi v^2}\,\mathcal Q_A\,b_{12}^2,\\
 \frac{\dd\sigma_{1\gamma}}{\dd E_R}&\simeq\frac{m_A}{2\pi v^2}\,\mathcal Q_A\,a_{11}^2\left(v^2-\frac{Q^2}{4\mu_A^2}\right)\,,
\end{aligned}
 \label{eq:onephoton}
\end{equation}
where $\mathcal Q_A(Q)=e^2Z^2F_A^2(Q)$ is the squared charge of the nucleus including its form factor $F_A$, and $\mu_A$ is the reduced mass of the DM-nucleus system. The elastic cross section carries an additional factor of order $v^2$. In the nonrelativistic limit, the spatial components of the axial-vector current are proportional to the DM spin, while its time component, which couples to the nuclear charge, is suppressed by the DM velocity. The time component of the transition vector current, by contrast, survives at leading order in the nonrelativistic expansion. This is why elastic scattering through one photon is weak, while excitation through the transition charge radius carries no such velocity suppression.

The anapole moment and the charge radius are both proportional to $g^2$. Their size also depends strongly on the scalar mass. If it is close to that of the DM, the loop integrals at small momentum transfer give, for $m_\mu\ll\Delta_\eta\ll m$,
\begin{equation}
\begin{aligned}
 a_{11}&\simeq\frac{e\,g^2}{48\pi^2\,m\,\Delta_\eta}\,\ln\frac{2\Delta_\eta}{m_\mu},\\
 b_{12}&\simeq\frac{e\,g^2}{48\pi^2\,m\,\Delta_\eta}\left[\ln\frac{2\Delta_\eta}{m_\mu}+\frac12\right],
\end{aligned}
 \label{eq:loops}
\end{equation}
These form factors exceed the generic size $1/m^2$ of such loops by a factor of order $m/\Delta_\eta$, which has a simple interpretation. The dark fermion fluctuates into a heavy scalar and a light muon at an energy cost of about $\Delta_\eta$. The smaller this cost, the farther the muon can move away from the scalar, and the larger the charge distribution seen by the photon. The growth stops when the gap drops below the muon mass, since the muon cloud cannot become larger than its Compton wavelength. The two form factors are of similar size, so that the difference between elastic scattering and excitation through one photon is due to the velocity.

\subsection{Two-photon exchange}\label{sec:twophoton}

The muon cloud that enhances the transition also opens a second way to scatter elastically, because an extended cloud of charge is easily deformed. In the electric field $\mathbf E$ of a nucleus the energy of a DM particle at rest changes by $-2\pi\alpha_E\mathbf E^2$, where the polarizability for $m_\mu\ll\Delta_\eta\ll m$ is
\begin{equation}
 \alpha_E\simeq\frac{\alpha\,g^2}{96\pi^2\,m\,\Delta_\eta^2}\left[2\ln\frac{2\Delta_\eta}{m_\mu}-1\right],
 \label{eq:alphaE}
\end{equation}
where $\alpha$ is the fine-structure constant. The expression at leading order in $1/m$ for arbitrary $\Delta_\eta/m_\mu$, which agrees with the corresponding limit of Ref.~\cite{Latimer:2016kdg}, is given in Appendix~\ref{app:loops} together with the loop functions for one photon. It approaches $\alpha g^2/(24\pi^2m\,m_\mu^2)$ if the gap is much smaller than the muon mass. In terms of diagrams this is the exchange of two photons in Fig.~\ref{fig:diagrams}(c), and the cross section is
\begin{equation}
 \frac{\dd\sigma_{2\gamma}}{\dd E_R}\simeq\frac{m_A}{2\pi v^2}\left(2\pi\alpha_E\,I_A\right)^2,
 \label{eq:twophoton}
\end{equation}
where $I_A(Q)$ is the Fourier transform of the squared electric field of the nucleus. Two-photon exchange does not involve the spin of the DM and is therefore free of the velocity suppression of the anapole moment. The two contributions to elastic scattering do not interfere after averaging over the DM spin. For the transition the two-photon amplitude is proportional to the real part of $h_1h_2^*$ and vanishes for the phase in Eq.~\eqref{eq:phase}, so that the two-photon exchange contributes to elastic scattering only.

For $m_\mu\ll\Delta_\eta\ll m$, the polarizability in Eq.~\eqref{eq:alphaE} grows like $1/\Delta_\eta^2$ while the form factors for one-photon exchange in Eq.~\eqref{eq:loops} grow like $1/\Delta_\eta$. Two-photon exchange is therefore most important when the scalar and the DM are nearly degenerate. If $Q^2/(4\mu_A^2)$ is small compared with $v^2$, Eqs.~\eqref{eq:loops} and \eqref{eq:alphaE} give for the ratio of the two elastic amplitudes
\begin{equation}
\begin{gathered}
 \left|\frac{\mathcal M_{2\gamma}}{\mathcal M_{1\gamma}}\right|\simeq\frac{\mathcal E_A}{v\,\Delta_\eta}\left[1-\frac{1}{2\ln(2\Delta_\eta/m_\mu)}\right],\\
 \mathcal E_A(Q)=\frac{I_A(Q)}{2Z F_A(Q)} .
\end{gathered}
 \label{eq:amplitudes}
\end{equation}
The coupling and the DM mass drop out. Up to a numerical factor, $\mathcal E_A$ is the electrostatic energy of the virtual muon near the nucleus. The second photon thus costs the ratio of this energy to the energy $\Delta_\eta$ of the virtual state, whereas the exchange of a single photon costs a factor $v$. If the scalar is much heavier than the DM, the anapole moment dominates, as expected~\cite{Chang:2014tea,Ovanesyan:2014fha,Kavanagh:2018xeh}. In xenon, however, $\mathcal E_A$ is $2.6\MeV$ at a momentum transfer of 50 MeV, which is typical of a low-energy recoil. For a typical DM velocity $v\simeq10^{-3}$, the two amplitudes are equal at a gap of about $2\GeV$. For a smaller gap the large charge of the nucleus and the small velocity of the halo particles more than make up for the additional power of $\alpha$. This mechanism applies to any Majorana fermion that couples to a charged scalar and a lepton of one chirality.
The corresponding numbers of recoils are compared in Sec.~\ref{sec:gap}.

\subsection{Relic abundance}\label{sec:relic}

The coupling $g$ can be determined by the thermal freeze-out mechanism for DM production, which takes place at a temperature $T_f\simeq m/27$. For TeV masses this is far above $\delta$ and, in most of the parameter space considered here, also well above $\Delta_\eta$, so that the fermions $\chi_{1,2}$ and the scalars $\eta^\pm$ are all present in the plasma~\cite{Baker:2018uox,IbarraWild,BTPportal}. Rapid conversions keep their relative abundances in equilibrium, and their total number density is governed by the effective cross section~\cite{Griest:1990kh,EdsjoGondolo}
\begin{equation}
 \langle\sigma_{\rm eff}v\rangle=\sum_{a,b}w_aw_b\,\langle\sigma_{ab}v\rangle,\quad
 w_a=\frac{n_a^{\rm eq}}{\sum_c n_c^{\rm eq}} .
 \label{eq:sigmaeff}
\end{equation}

The result is determined mainly by the coannihilation of the two fermions, whose $s$-wave cross section for a massless muon is
\begin{equation}
 \sigma v\left(\chi_1\chi_2\to\mu^+\mu^-\right)=\frac{m^2\,g^4}{8\pi\,(m^2+m_\eta^2)^2} .
 \label{eq:coann}
\end{equation}
Two scalars of equal charge could also annihilate into two muons through the exchange of $\chi_1$ or $\chi_2$. Each exchange involves the square of a Yukawa coupling, and because $h_1^2=g^2$ but $h_2^2=-g^2$, the two amplitudes cancel in the limit of degenerate fermions. This is another consequence of the dark $U(1)$ charge, which forbids processes that change this charge by two units in the degenerate limit. When $\Delta_\eta\ll T_f$, each Majorana fermion accounts for one third and each charged scalar for one sixth of the total dark-sector number density, and we obtain
\begin{equation}
 \langle\sigma_{\rm eff}v\rangle\simeq\frac{g^4}{144\pi\,m^2} .
 \label{eq:fourth}
\end{equation}
The observed abundance $\Omega_\chi h^2=0.120$~\cite{Planck} requires $\langle\sigma_{\rm eff}v\rangle\simeq2.2\times10^{-26}\,\mathrm{cm}^3\,\mathrm{s}^{-1}$, close to the standard value for thermal relics~\cite{Steigman:2012nb}.\footnote{For a general relative phase $\varphi$ of the couplings the right-hand side of Eq.~\eqref{eq:fourth} is multiplied by $1+\cos^2\varphi$. The phase that maximizes the transition thus also allows the largest thermal coupling.} Our calculation with micrOMEGAs~\cite{Micromegas} adds gauge interactions, $p$-wave annihilation and, for charged initial states, a separate Coulomb correction (see Appendix~\ref{app:inputs}), which lower the coupling by up to about 10\%. For $m$ from 0.5 to $5\TeV$ and $\Delta_\eta$ up to $3\GeV$ the thermal coupling is
\begin{equation}
 g\simeq0.91\left(\frac{m}{1\TeV}\right)^{1/2}\,,
 \label{eq:thermal}
\end{equation}
which holds to within about 6\% as the other parameters change. This relation implies that the strength of the transition depends only weakly on the DM mass. The square of the thermal coupling grows in proportion to $m$ and compensates the factor $1/m$ in Eq.~\eqref{eq:loops}, so that $a_{11}$ and $b_{12}$ of a thermal relic vary by no more than about 30\% between 0.5 and $5\TeV$.

The relic abundance thus fixes the coupling once the masses are given. The signal in xenon then depends only on the spectrum of the dark sector, that is, on the DM mass, the splitting and the scalar mass gap. We now ask which spectrum leads to the LZ candidate and begin with the kinematics, in which the DM mass and the splitting enter together.

\section{High-energy recoils in xenon}\label{sec:recoils}
In this section, we examine how our model can account for the LZ candidate.
\subsection{Kinematics and the dark matter mass}\label{sec:kinematics}

To transfer the momentum $Q$ to a nucleus, a DM particle needs at least the speed
\begin{equation}
 v_{\min}(E_R)=\frac{Q}{2\mu_A}+\frac{\delta}{Q},
 \label{eq:vmin}
\end{equation}
where $\delta=0$ for elastic scattering. The second term grows towards small $Q$ and forbids excitation at low recoil energies. The speed required for excitation is smallest at the recoil energy $E_*=(\mu_A/m_A)\,\delta$, where it is equal to $v_*=\sqrt{2\delta/\mu_A}$. This absolute threshold amounts to $730\kms$ in xenon for $m=2\TeV$ and $\delta=340\keV$. We use the standard halo model~\cite{Baxter:2021pqo}, a Maxwellian velocity distribution with $v_0=238\kms$ that is truncated at the Galactic escape speed $v_{\rm esc}=544\kms$. In the laboratory frame the fastest particles then reach about $800\kms$, so that only the tail of the distribution can excite $\chi_2$.

These relations explain why DM much heavier than the xenon nucleus is well suited to producing recoils near 248 keV. For $m\gg m_A$, the reduced mass $\mu_A$ approaches $m_A$, so the recoil energy $E_*$ at which excitation requires the lowest speed approaches $\delta$. A splitting of about 300 keV thus favors recoils near the candidate.

For a lighter DM particle, two effects reinforce each other. The reduced mass is smaller, so that a given recoil requires a higher speed, and halo particles can then produce a recoil of 248 keV only if the splitting is smaller as well. Both effects lower the energy at which excitation is easiest and shift the recoils away from the candidate. For DM masses below about 400 GeV this energy is lower than 248 keV for every splitting that halo particles can excite.

For larger masses the number density of halo particles decreases as $1/m$. The signal nevertheless remains sizable. The thermal coupling compensates the factor $1/m$ in the loops, as shown in Sec.~\ref{sec:relic}, and the larger reduced mass lowers the speed required for a given recoil, so that a larger fraction of the halo particles can take part in the excitation. The LZ candidate can therefore be explained over a wide range of masses. We consider DM masses from 0.5 to $5\TeV$. The lower end lies above the reach of slepton searches for compressed spectra discussed in Sec.~\ref{sec:scalar}, while at the upper end the thermal coupling is about 2 and remains perturbative. In the rest of this section we take $m=2\TeV$ as an example. Other masses will be considered in Sec.~\ref{sec:parameters}.

\subsection{Expected event numbers}\label{sec:events}

The recoil rate per unit target mass is
\begin{equation}
 \frac{\dd R}{\dd E_R}=\frac{\rho_\chi}{m}\sum_A n_A\int_{v>v_{\min}}\!\dd^3v\,f(\mathbf v)\,v\,\frac{\dd\sigma_A}{\dd E_R},
 \label{eq:rate}
\end{equation}
with $n_A$ nuclei of isotope $A$ per unit mass of natural xenon, the velocity distribution $f(\mathbf v)$ in the laboratory frame and a local DM density of $\rho_\chi=0.3\GeV\,\mathrm{cm}^{-3}$~\cite{Baxter:2021pqo}. Excited particles from the early Universe have long decayed, so the halo consists of $\chi_1$.

The excitation through the charge radius probes the charge distribution of the nucleus, which can be measured in electron scattering. For xenon we use the Fermi distribution determined in a measurement on $^{132}$Xe~\cite{SCRIT} and adjust its radius to the measured charge radii of the other isotopes~\cite{AngeliMarinova}. The data extend to a momentum transfer of $1.5\,\mathrm{fm}^{-1}$ and thus include the LZ candidate at $Q\simeq1.25\,\mathrm{fm}^{-1}$. A measured distribution is valuable here, because the candidate lies close to the second minimum of the form factor, where the cross section depends strongly on the thickness of the nuclear surface.

The two appendices describe how we calculate the scattering cross sections. We include the magnetization of the nucleus, which dominates one-photon elastic scattering above about 75 keV. It increases the number of excitation events by less than 10\% in the two solutions of Table~\ref{tab:solutions} and by more for wider scalar mass gaps. Since the momenta of the two photons inside a nucleus can be comparable to the muon mass, we also keep the momentum dependence of the polarizability. If the nucleus is excited between the two photons, both of them can couple to the same nucleon. According to the estimate in Appendix~\ref{app:inputs} this raises the number of low-energy recoils from two-photon exchange by 40\% for a gap of 40 MeV and by a factor of about two for a gap of a few GeV. The contribution is included in all event numbers below.

For the LZ exposure of 2.84 tonne-years and the published efficiency~\cite{LZ} we divide the recoil spectrum into three parts. The high-energy range, 200--300 keV, contains the candidate. The intermediate range, 50--200 keV, receives recoils from excitation and a few from elastic scattering. In the low-energy range, 5.4--50 keV, practically all recoils are elastic. Their number is limited by the LZ search for low-energy recoils~\cite{LZlow}. Expressed in our exposure, the published upper limits on spin-independent scattering correspond to between 0.9 and 1.5 recoils in this range for all WIMP masses from 20 GeV to $5\TeV$. For a nearly degenerate scalar the elastic recoils are distributed like those of a WIMP with a mass of about 30 GeV, for which the limit is 1.1, and we require fewer low-energy recoils than this.

Once the DM mass, the gap and the coupling are given, the observed energy selects a range of splittings. We compare them by means of the likelihood for a single event at the energy $E_0=248\keV$,
\begin{equation}
 L(\delta)\propto e^{-N}\int\!\dd E_R\;\frac{\dd N}{\dd E_R}\;G(E_0-E_R),
 \label{eq:likelihood}
\end{equation}
where $\dd N/\dd E_R$ is the spectrum of events expected in the LZ exposure, $N$ is their total number and $G$ is a Gaussian with the energy resolution of the detector. We call the splitting for which the likelihood is largest the preferred splitting. A smaller splitting makes recoils near the candidate more frequent, but it also raises the total number of events, which the factor $e^{-N}$ penalizes. A lower overall normalization of the excitation spectrum weakens this penalty and favors smaller splittings.

Table~\ref{tab:solutions} lists two thermal solutions for $m=2\TeV$ and a scalar mass gap of $2.2\GeV$. They differ only in the splitting, which is the preferred one of 318 keV in the first case and 340 keV in the second. For the preferred splitting 0.28 events are expected in the high-energy range but only about 0.1 at low energy. The muon portal can thus account for the LZ candidate with very few recoils at low energies. In the sideband at approximately 350--590 keV, where no event was observed~\cite{LZ,Rodd}, both solutions predict fewer than 0.1 events.

\begin{table}[tb]
\centering
\caption{Two thermal solutions for the LZ candidate with $m=2\TeV$, $\Delta_\eta=2.2\GeV$ and $g=1.322$. The first has the preferred splitting, the second a larger one. Event numbers refer to the LZ exposure of 2.84 tonne-years and to true recoil energy after selection. Those at low energy are given separately for elastic scattering through one and two photons.}
\label{tab:solutions}
\setlength{\tabcolsep}{2.5pt}
\begin{tabular*}{\linewidth}{@{\extracolsep{\fill}}cccccc@{}}
\toprule
$\delta$ [keV] & \multicolumn{5}{c}{Events at $E_R$ [keV]}\\
\cmidrule(lr){2-6}
 & \multicolumn{2}{c}{5.4--50} & 50--200 & 200--300 & 350--590\\
 & $1\gamma$ & $2\gamma$ & & & \\
\midrule
318 & 0.046 & 0.052 & 0.43 & 0.28 & 0.09\\
340 & 0.046 & 0.052 & 0.10 & 0.11 & 0.05\\
\bottomrule
\end{tabular*}
\end{table}

The numbers in Table~\ref{tab:solutions} can be understood from the cross sections of various channels. If only the response of the nuclear charge is considered, as in Eq.~\eqref{eq:onephoton}, the cross section for the excitation exceeds that for elastic scattering through one photon by more than a factor of $10^5$ at the same speed and recoil energy. The event numbers differ much less. Only about 0.5\% of the halo particles are fast enough to excite $\chi_2$ at the preferred splitting, and the squared charge form factor of xenon is about a thousand times smaller at the energy of the candidate than at 20 keV. It turns out that these two effects offset most of the advantage of the transition, so that the high-energy range receives only about six times as many events as one-photon exchange produces at low energy.

\subsection{Dependence on the mass splitting}\label{sec:splitting}

\begin{figure*}[t]
\centering
\includegraphics[width=\linewidth]{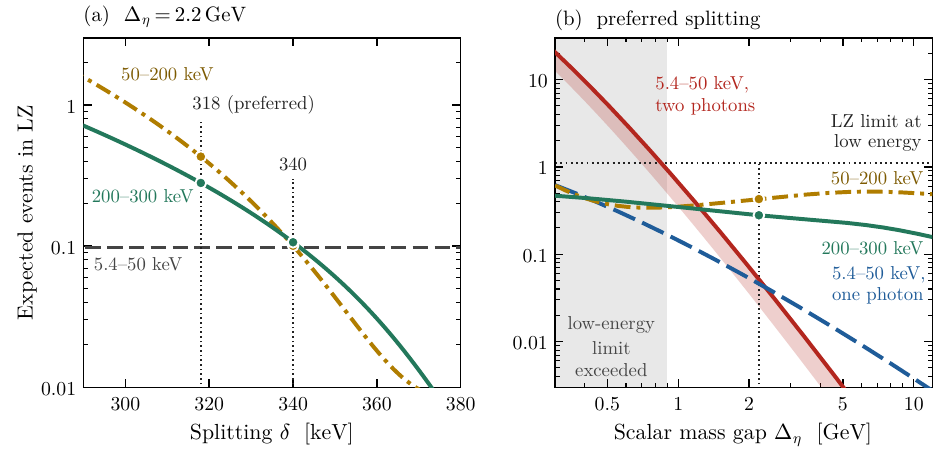}
\caption{Expected number of events in the LZ exposure for the thermal coupling and $m=2\TeV$. (a) Dependence on the splitting for a scalar mass gap of $2.2\GeV$. Vertical dotted lines mark the two solutions of Table~\ref{tab:solutions}. (b) Dependence on the scalar mass gap for the preferred splitting. Low-energy recoils are shown separately for the exchange of one and two photons, and the lower edge of the band neglects the coupling of both photons to the same nucleon. The horizontal dotted line is the limit on the total number of low-energy recoils derived from the LZ search, which is exceeded in the gray region, and the vertical one marks the gap of $2.2\GeV$.}
\label{fig:events}
\end{figure*}

We now examine how the fermion mass splitting and the scalar mass gap shape these results. The splitting determines how the excitation events are distributed between the intermediate- and high-energy ranges. Figure~\ref{fig:events}(a) shows this for the gap of $2.2\GeV$. For the charge distribution inferred from electron scattering~\cite{SCRIT,Ohnishi:2018} (see Appendix~\ref{app:inputs}), the squared charge form factor of xenon has a second peak near 160 keV and falls to its second minimum near 300 keV, so that for a small splitting most recoils have intermediate energies. A larger splitting suppresses small momentum transfers. The number of events then decreases in both ranges, but faster in the intermediate range, so that the recoils move towards the energy of the candidate. The two curves cross near 338 keV.

For the preferred splitting of 318 keV the intermediate range receives somewhat more recoils than the high-energy range, but fewer than one, in agreement with the data~\cite{LZ}. If the splitting is raised to 340 keV, the number in the high-energy range falls from 0.28 to 0.11, whereas that in the intermediate range falls from 0.43 to 0.10. The high-energy range then receives slightly more events than the intermediate range, and the likelihood is still about two thirds of its maximum. The data thus allow splittings for which most recoils have intermediate energies as well as splittings for which more of them lie near the candidate.

\subsection{Dependence on the scalar mass gap}\label{sec:gap}

Fig.~\ref{fig:events}(b) shows how the event numbers depend on the scalar mass gap. For every gap the coupling follows from the relic abundance and the splitting is the preferred one. The thermal coupling changes by only 6\% over the range of the figure, so that the low-energy recoils directly reflect the behavior of the loops. For gaps well above the muon mass, the recoils from the anapole moment decrease as $1/\Delta_\eta^2$ and those from two-photon exchange as $1/\Delta_\eta^4$, up to logarithms. With photons that couple to the same nucleon included (see Sec.~\ref{sec:events}), the two numbers are equal at a gap of $2.3\GeV$, close to the estimate for the amplitudes in Sec.~\ref{sec:twophoton}. For a nearly degenerate scalar, the two-photon exchange dominates by far. At $\Delta_\eta=40\MeV$, below the range of Fig.~\ref{fig:events}(b), it gives more than 700 low-energy recoils, compared with two or three from the anapole moment. This is why the gap cannot be arbitrarily small. At $m=2\TeV$ the limit on low-energy recoils requires it to be wider than about $0.9\GeV$. Smaller gaps lie in the gray region of the figure.

At fixed DM mass and splitting, a narrower scalar mass gap enhances the excitation with little change in the shape of the excitation spectrum. The stronger transition also raises the preferred splitting, and close to the lower limit on the gap about 0.35 events are expected in the high-energy range and as many in the intermediate range. On the other hand, towards wider gaps the low-energy recoils quickly become rarer, whereas the numbers in the intermediate and the high-energy range vary much less. A wider gap weakens the transition, but the preferred splitting then becomes smaller and more halo particles are able to excite the heavier state. The high-energy range still receives 0.23 events at a gap of $5\GeV$ and 0.175 at $10\GeV$, together with about 0.5 recoils in the intermediate range, while at most 0.02 low-energy recoils are expected. Gaps of the order of $10\GeV$ are therefore viable as well.

\subsection{Predictions and uncertainties}\label{sec:predictions}

Our model makes two testable predictions for xenon recoils. First, the recoils from the excitation lie mainly above 100 keV, as does the candidate, while only a few elastic recoils are expected at low energy. Elastic scattering alone, whose rate falls with the recoil energy, does not lead to such a pattern. With ten times the present exposure, the solution of Table~\ref{tab:solutions} with the preferred splitting predicts about four recoils between 100 and 200 keV, three in the high-energy range and one at low energy. For a splitting of 340 keV about one recoil is expected in each of the three ranges.

Second, our model predicts an annual modulation of the event rate in the high-energy range. Excitation is most likely around the beginning of June, when the Earth moves fastest through the halo~\cite{McCabe:2026crm}. For the solutions of Table~\ref{tab:solutions} the rate in the high-energy range is then two to three times as large as in early December. Interestingly, the LZ candidate was recorded on 16 June 2023~\cite{LZ}.

The expected numbers depend mainly on the charge distribution of the xenon nucleus (see also Ref.~\cite{BaerArgon}). If the thickness of its surface is varied within the experimental error, the number in the high-energy range changes by up to about 10\% for the preferred splitting, and the splitting for which the intermediate and the high-energy range receive equal numbers lies between 335 and 342 keV. If the end of the velocity distribution~\cite{GhoshHalo,ShaoHalo,DeasonEscape} or the detection efficiency~\cite{Newstead:2026znk} is changed and the preferred splitting is determined again, the number in the high-energy range varies by only a few percent.

\section{Further limits and parameter space}\label{sec:tests}

The interactions that lead to high-energy recoils in xenon also give rise to signals in the Sun and at colliders. We discuss them in turn and then combine all limits.

\subsection{Annihilation in the Sun}\label{sec:sun}

DM particles that fall into the Sun gain speed in its gravitational field, so that many of them can excite $\chi_2$ on solar nuclei, mostly iron, even though they are too slow to do so on Earth. Those that lose enough energy become bound~\cite{NWYcapture,MenonCapture}. Whether particles with inelastic interactions settle in the solar core depends on their elastic scattering~\cite{NWYcapture,Blennow:2018xwu}, which here proceeds mainly through two-photon exchange and brings them to thermal equilibrium in a time much shorter than the age of the Sun. With a capture rate $C_\odot$ and an annihilation coefficient $C_A$ the number of captured particles obeys $\dot N=C_\odot-C_AN^2$, and the annihilation rate today is
\begin{equation}
 \Gamma_A=\frac{C_\odot}{2}\,\tanh^2\!\left(t_\odot\sqrt{C_\odot C_A}\right),\quad t_\odot=4.57\ \mathrm{Gyr}.
 \label{eq:sun}
\end{equation}

Two properties of the muon portal keep the neutrino signal small. The first is the nature of the final states. Since $\chi_2$ decays quickly, annihilation involves two identical Majorana fermions, for which the $\mu^+\mu^-$ channel is suppressed by helicity or by the small velocity. The muons are moreover stopped in the solar medium before they decay and produce only low-energy neutrinos. Energetic neutrinos arise from rarer final states with a radiated electroweak boson~\cite{Bell:2011if,Garny:2011ii} or with a pair of gauge bosons produced at one loop~\cite{GarnyReview}, and an annihilation at $m=1\TeV$ gives on average only 14\% of the detectable signal of a $W^+W^-$ pair. For the same reason the annihilation cross section in the Galactic halo is at most about $3\times10^{-29}\,\mathrm{cm}^3\,\mathrm{s}^{-1}$, nearly three orders of magnitude below the effective cross section at freeze-out. The gamma-ray signal of annihilation into muons has been studied in Ref.~\cite{Garny:2013ama}. The second property is that annihilation, whose cross section is proportional to $g^4$, does not reach equilibrium with capture. It proceeds at 50\% and 40\% of the equilibrium rate in the two solutions of Table~\ref{tab:solutions}.

We compare the predicted signal in IceCube with that of the $W^+W^-$ channel at the published 90\% C.L.\ upper limit on the spin-dependent DM-proton cross section~\cite{IceCube}. We define the signal ratio $R_\odot$ as in Appendix~\ref{app:inputs} to characterize the approximate constraint, {\it i.e.}, $R_\odot <1$. In the benchmarks given in Table~\ref{tab:solutions} the values of $R_\odot$ are 0.25 and 0.14, well below unity. Moreover, for $m=1\TeV$ and the preferred splitting, such a condition requires a gap of more than $1.8\GeV$, compared with $1.1\GeV$ from the low-energy recoils, while at $2\TeV$ the two limits are nearly the same. The flux is sensitive to the solar inputs, because far from equilibrium it depends quadratically on the capture rate. If $C_\odot$ is raised by 20\% and the volume occupied by the captured particles is halved, the limit at $1\TeV$ rises to $2.5\GeV$, and both solutions of the table remain allowed.

\subsection{The charged scalar}\label{sec:scalar}

At colliders the charged scalar can be produced in pairs and behaves like a right-handed smuon. Since the low-energy data require the gap to be much wider than the muon mass, it decays promptly through $\eta^+\to\chi_{1,2}\,\mu^+$, and the muon carries an energy of only about $\Delta_\eta$ in the rest frame of the scalar. For a single right-handed smuon, the ATLAS search for compressed spectra reaches about 150 GeV at a gap of $8.2\GeV$~\cite{ATLAS:2019lng}. The reach of 250--350 GeV for gaps of 20--100 GeV assumes degenerate left- and right-handed smuons~\cite{ATLASsoft}. Both searches probe masses below those considered here. A muon collider with $\sqrt{s}>2m_\eta$ could probe the charged scalar through both electroweak production and $t$-channel exchange of $\chi_{1,2}$~\cite{JueidNasri}.

The scalar and the dark fermions also contribute to the anomalous magnetic moment of the muon. The shift $-g^2m_\mu^2/(96\pi^2m^2)$ is about $-10^{-11}$ for $ m\approx m_\eta \sim \mathcal{O}(1\TeV)$, which lies below the present uncertainties of the measurement~\cite{MuonG2} and of the Standard Model prediction~\cite{WP25}. Therefore, the muon $g-2$ measurement cannot provide a useful constraint on our model.

\begin{figure}[!t]
\centering
\includegraphics[width=\linewidth]{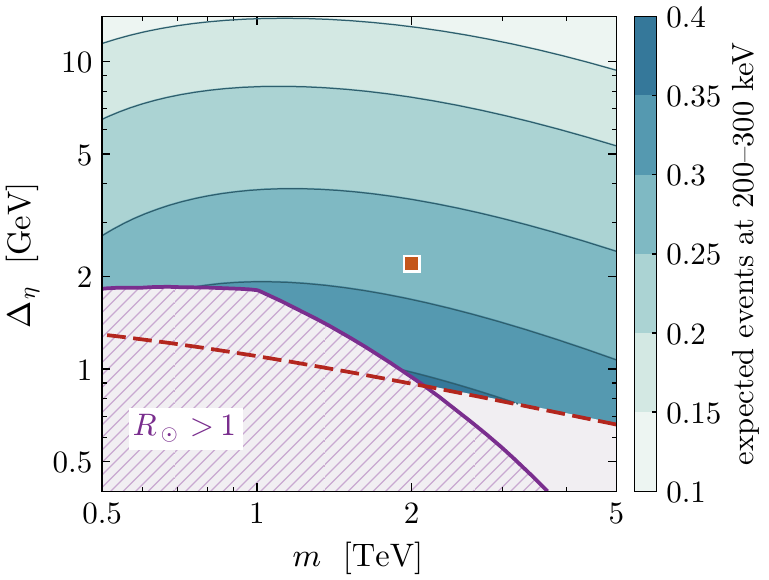}
\caption{Expected number of events in the high-energy range (200--300 keV) as a function of the DM mass and the scalar mass gap, for the thermal coupling, the preferred splitting and the central value of the nuclear surface thickness. Below the dashed red line the number of low-energy recoils exceeds the limit derived from the LZ search. In the hatched region the solar neutrino signal exceeds the IceCube reference. The square symbol marks the masses of the solutions in Table~\ref{tab:solutions}.}
\label{fig:parameters}
\end{figure}

\subsection{Allowed parameter space}\label{sec:parameters}

Fig.~\ref{fig:parameters} shows the expected event number in the high-energy 200--300 keV range as a function of the DM mass and the scalar mass gap, together with the limits from low-energy recoils and from solar neutrinos. To make the plot, we use the thermal coupling to reproduce the correct DM relic abundance, and the fermion mass splitting is chosen to be the preferred value. Solutions exist for all DM masses from 0.5 to $5\TeV$. The gap has to be wider than about $1.8\GeV$ for masses up to $1\TeV$ and wider than about $0.7\GeV$ at $5\TeV$. This limit is set by solar neutrinos up to $2.1\TeV$ and by low-energy recoils above. Close to it 0.3 to 0.35 events are expected in the high-energy range, so that the probability to observe at least one is close to 30\%. The number decreases slowly towards wider gaps. We also label the first benchmark with $\delta=318$\,keV in this figure as a square mark.

The dependence on the DM mass is weak. At a gap of $5\GeV$, for example, between 0.20 and 0.24 events are expected for all masses in Fig.~\ref{fig:parameters}. The thermal coupling and the larger reduced mass make up for part of the smaller number density of heavy halo particles, as discussed in Sec.~\ref{sec:kinematics}. The preferred splitting compensates most of the rest. It becomes slightly smaller towards the upper end of the mass range and thereby lowers the speed that is needed for excitation.

\section{Conclusions}\label{sec:conclusion}

We have shown that thermal Majorana DM in the muon portal can account for the LZ recoil candidate at 248 keV with very few recoils at low energies. The transition between two Majorana fermions has a charge radius and is coherent over the nucleus, whereas the elastic scattering through one photon is suppressed by the small halo velocity. The size of the coupling is fixed by the observed DM relic abundance, and the nuclear response is taken from electron scattering at the momentum transfer of the candidate. The kinematics of the transition favors DM much heavier than the xenon nucleus. The signal remains sizable at such masses, because the thermal coupling grows with the mass and a larger fraction of the halo particles can take part in excitation. We find solutions that are compatible with the low-energy data, solar neutrinos and collider searches for DM masses from 0.5 to $5\TeV$ and scalars from less than one to more than ten GeV heavier than the fermion DM.

The analysis has also clarified the role of two-photon exchange. If the scalar is close in mass to the DM, the muon in the loop forms an extended cloud of charge. This strengthens the transition, and it also makes the DM particle polarizable. The resulting elastic scattering through two photons is coherent and not suppressed by the velocity, and it exceeds scattering through the anapole moment if the scalar is heavier than the DM by less than about $2\GeV$. For a thermal relic with a mass of $2\TeV$ and a gap of 40 MeV it would have left hundreds of recoils in the low-energy data, compared with two or three from the anapole moment. This result does not depend on the origin of the LZ candidate. It applies whenever Majorana dark matter couples to a light charged lepton and a nearly degenerate scalar, and it is relevant for the interpretation of direct searches in this class of models.

For equal coupling strengths, the approximate dark $U(1)$ symmetry of the pseudo-Dirac pair protects the splitting of about 300 keV against large radiative corrections. If the heavier fermion couples more strongly to muons than the lighter one, elastic scattering is weakened relative to excitation and a smaller scalar mass gap becomes possible, at the cost of this protection.

The energy distribution of the recoils makes the model testable. The recoils from the transition are expected mainly between 100 and 300 keV, and a larger splitting moves them to higher energies. At ten times the present xenon exposure, the first solution of Table~\ref{tab:solutions} with $\delta = 318$\,keV predicts about seven recoils between 100 and 300 keV and one below 50 keV, which distinguishes the transitional process from elastic scattering. More precise electron scattering data on xenon at momentum transfers above $1\,\mathrm{fm}^{-1}$ would sharpen the prediction for the energy range of the candidate. Solar neutrinos provide an independent test for masses around $1\TeV$. At colliders the charged scalar decays to a soft muon and a dark fermion, and a muon collider could produce it directly at TeV masses. The recoil rate and the solar neutrino flux are governed by the same coupling as the relic abundance, so that their combination can probe the thermal origin of DM in the muon portal.

\begin{acknowledgments}
D.H. is supported in part by the National Key Research and Development Program of China under Grant No.~2024YFC2207204 and by the National Astronomical Observatories, Chinese Academy of Sciences under Grant No.~E4TG6601.
This work was also supported by the National Natural Science Foundation of China (NSFC) under Grant No.~12547104.
OpenAI Codex was used to assist with numerical cross-checks and language editing.
\end{acknowledgments}

\appendix

\section{Loop functions}\label{app:loops}

\paragraph{One photon.} The form factors in Eq.~\eqref{eq:vertices} are the sum of the two diagrams in Fig.~\ref{fig:diagrams}(a) and (b) and their charge conjugates. We neglect $\delta$ in the loops and keep it in the kinematics. With $Q^2=-q^2$ they can be written as $a_{11}=g^2\mathcal A$, $b_{12}=g^2\mathcal F$ and $\mu_{12}=g^2\mathcal M$, where
\begin{align}
\begin{split}
 \mathcal A&=\frac{e}{16\pi^2}\int_0^1\!\dd x\,
 \bigg[\frac{x^2z}{2}J_0(D_f)+2x^3J_1(D_f)\\
 &\hspace{1.2em}-\frac{x^3}{2}J_0(D_s)+2x^3J_1(D_s)\bigg],
\end{split}\\
\begin{split}
 \mathcal F&=\frac{e}{16\pi^2}\int_0^1\!\dd x\,x^3
 \bigg[K_0(D_f)-K_0(D_s)\\
 &+\frac{D_f+z^2m^2+m_\mu^2}{D_f}J_1(D_f)\\
 &-\frac{2xz\,m^2}{D_s}J_1(D_s)\bigg],
\end{split}\\
 \mathcal M&=\frac{em}{16\pi^2}\int_0^1\!\dd x\,x^2z\left[J_0(D_f)+J_0(D_s)\right].
\end{align}

Here $x$ is the sum of the Feynman parameters of the two propagators attached to the photon, $u$ their relative weight and $z=1-x$. The denominators for photon emission from the muon and from the scalar are $D_f=z(m_\eta^2-xm^2)+xm_\mu^2$ and $D_s=x(m_\eta^2-zm^2)+zm_\mu^2$, and
\begin{equation}
\begin{gathered}
 J_0(D)=\int_0^1\!\frac{\dd u}{D+\beta u(1-u)},\\
 J_1(D)=\int_0^1\!\frac{u(1-u)\,\dd u}{D+\beta u(1-u)},\\
 K_0(D)=\int_0^1\!\frac{\dd u}{\beta}\ln\!\left[1+\frac{\beta u(1-u)}{D}\right],\quad \beta=x^2Q^2 .
\end{gathered}
\end{equation}
For $Q^2\to0$ the function $K_0(D)$ approaches $1/(6D)$. For $\delta=0$ the vector form factors reproduce those of a Dirac fermion with coupling $\sqrt2\,g$~\cite{IbarraWild,Kavanagh:2018xeh}. The axial-vector part agrees with the Majorana anapole moment for a single chiral coupling $g$~\cite{Sandick,Ibarra:2024mpq}. General expressions for diagonal and transition moments can be found in Ref.~\cite{IbarraReichard}. At the momentum transfer of the LZ candidate $a_{11}$ and $b_{12}$ are smaller than at $Q^2=0$, by about 10\% for gaps of a few GeV and by about 25\% for 40 MeV, whereas $\mu_{12}$ hardly changes.

The enhancement at small $\Delta_\eta$ comes from the region $z\to0$, where $D_f\simeq m_\mu^2+2m\Delta_\eta z+m^2z^2$. For $Q^2=0$ and $\Delta_\eta\ll m$ the leading terms can be integrated in closed form,
\begin{equation}
\begin{gathered}
 \mathcal A\simeq\frac{e}{48\pi^2\,m\,m_\mu}\,H(\xi),\\
 \mathcal F\simeq\frac{e}{96\pi^2\,m\,m_\mu}\left[3H(\xi)+\xi H'(\xi)\right],\\
 H(\xi)=\frac{\operatorname{arccosh}\xi}{\sqrt{\xi^2-1}},
\end{gathered}
 \label{eq:closed}
\end{equation}
with $\xi=\Delta_\eta/m_\mu$. For $\xi<1$ the function continues to $H=\arccos\xi/\sqrt{1-\xi^2}$. These expressions agree with the full integrals within about 3\% for $\Delta_\eta\le10\GeV$ at $m=1\TeV$, and their limit for large $\xi$ reproduces Eq.~\eqref{eq:loops}. The decay $\chi_2\to\chi_1\gamma$ involves only the magnetic moment and has the width $\Gamma=\mu_{12}^2(0)\,\delta^3/\pi$ for $\delta\ll m$.

\paragraph{Two photons.} If $m$ is large compared with $\Delta_\eta$ and $m_\mu$, the scalar in the loop is at rest and the muon moves in the potential $\pm e\,[A^0(\mathbf x)-A^0(0)]$, where the scalar sits at the origin. In a homogeneous electric field, the expansion of the muon propagator to second order in the field yields the energy shift $-2\pi\alpha_E\mathbf E^2$ of the DM particle with
\begin{equation}
 \alpha_E=\frac{\alpha\,g^2}{96\pi^2\,m}\int_0^\infty\!\dd\nu\;\frac{\nu^2}{\nu^2+\Delta_\eta^2}\;\frac{5M^2-3\nu^2}{M^5},
 \label{eq:alphaint}
\end{equation}
where $M^2=m_\mu^2+\nu^2$ and $\nu$ is the Euclidean energy of the muon in the loop. This integral and the corresponding one for a magnetic field can be solved in closed form,
\begin{equation}
\begin{gathered}
 \alpha_E=\frac{\alpha\,g^2}{96\pi^2\,m\,m_\mu^2}\;\frac{4-\xi^2-\xi(5-2\xi^2)H(\xi)}{(1-\xi^2)^2},\\
 \beta_M=\frac{\alpha\,g^2}{48\pi^2\,m\,m_\mu^2}\;\frac{1-\xi H(\xi)}{1-\xi^2}.
\end{gathered}
 \label{eq:polarizabilities}
\end{equation}
For $\xi\gg1$ the first expression reduces to Eq.~\eqref{eq:alphaE}. Both agree with the exact one-loop results of Ref.~\cite{Latimer:2016kdg} for $m\gg\Delta_\eta,m_\mu$. In units with $e^2=4\pi\alpha$ the amplitude in Eq.~\eqref{eq:twophoton} is $I_A(Q)=\int\!\dd^3x\,e^{i\mathbf Q\cdot\mathbf x}\,\mathbf E^2(\mathbf x)$ as long as the momenta of the two photons are small compared with the muon mass. Inside a nucleus they are of similar size, and in the calculation we keep them in the muon loop. This lowers the number of low-energy recoils from two-photon exchange by 7\% for a gap of 40 MeV and by 2\% for $3\GeV$. The expressions for other leptons follow from the replacement of $m_\mu$ by the lepton mass.

\section{Cross sections and numerical inputs}\label{app:inputs}

\paragraph{Scattering.} Using the nonrelativistic formalism of Ref.~\cite{Barello} and averaging over the DM spin, we obtain the one-photon cross sections on a nucleus $A$,
\begin{align}
 \begin{split}
 \frac{\dd\sigma_{\rm in}}{\dd E_R}&=\frac{m_A}{2\pi v^2}\bigg[\mathcal Q_A\left(b_{12}+\frac{\mu_{12}}{2m}\right)^2\\
 &\quad+\frac{\mu_{12}^2}{Q^2}\left(\mathcal Q_A\,(v^2-v_{\min}^2)+\mathcal B_A\right)\bigg],
 \end{split}\\
 \frac{\dd\sigma_{1\gamma}}{\dd E_R}&=\frac{m_A\,a_{11}^2}{2\pi v^2}\left[\mathcal Q_A\left(v^2-\frac{Q^2}{4\mu_A^2}\right)+\mathcal B_A\right].
\end{align}
The charge response is $\mathcal Q_A=e^2Z^2F_A^2(Q)$, where $F_A$ is the Fourier transform of the charge distribution, normalized to $F_A(0)=1$,
\begin{equation}
 \varrho_A(r)\propto\left[1+\exp\!\left(4\ln3\,\frac{r-c_A}{t}\right)\right]^{-1}.
\end{equation}
Electron scattering on $^{132}$Xe gives $c=5.42\,\mathrm{fm}$ and a surface thickness $t=2.71^{+0.29}_{-0.38}\,\mathrm{fm}$~\cite{SCRIT,Ohnishi:2018}. We use this thickness for all isotopes and determine $c_A$ from the measured rms charge radii $\langle r^2\rangle^{1/2}$, which lie between 4.77 and $4.80\,\mathrm{fm}$~\cite{AngeliMarinova}. With $\langle r^2\rangle=\frac35c_A^2+\frac75\pi^2a^2$ and $a=t/(4\ln3)$ this reproduces the fitted value of $c$ for $^{132}$Xe. If the radius is kept at the measured value, the electron scattering data restrict the thickness to the range from 2.53 to $2.84\,\mathrm{fm}$, which we use for the uncertainties in Sec.~\ref{sec:predictions}. The response $\mathcal B_A$ to the magnetization of the nucleus is calculated with the shell-model form factors of Refs.~\cite{Fitzpatrick:2012ix,Anand} and neglected for $^{124}$Xe and $^{126}$Xe, for which these references do not provide form factors.

Both photons can also couple to the same nucleon~\cite{Garani:2021ysl}. We consider an excited intermediate state of the nucleus and keep the nucleon in its ground state. We estimate this contribution for the electric and the magnetic polarizability, with the charges and magnetic moments of the nucleons and with Pauli blocking in a Fermi gas with a Fermi momentum of 240 MeV. It increases the number of low-energy recoils from two-photon exchange by factors of 1.4, 1.9 and 2.1 for gaps of 40 MeV, 0.8 GeV and $3\GeV$, and by a factor of two in the solutions of Table~\ref{tab:solutions}. Even if its amplitude is doubled, the low-energy recoils in these solutions remain below the LZ limit. Elastic scattering through $Z$ exchange or through two successive one-photon transitions $\chi_1\to\chi_2\to\chi_1$ is negligible.

\paragraph{Event rates.} The velocity of the Sun in the Galactic frame is $(11.1,250.24,7.25)\kms$, to which we add the orbital velocity of the Earth~\cite{Baxter:2021pqo}. The velocity distribution is averaged over the run from 27 March 2023 to 1 April 2024. Event numbers follow from Eq.~\eqref{eq:rate}, the exposure and the efficiency in Fig.~S2 of Ref.~\cite{LZ}. For the sideband at 350--590 keV we assume unit efficiency. The energy resolution in Eq.~\eqref{eq:likelihood} is $23\keV\,(E_R/248\keV)^{1/2}$, and $N$ is the sum over the three energy ranges and the sideband.

\paragraph{Relic abundance.} The model is implemented with LanHEP~\cite{LanHEP} and solved with micrOMEGAs~\cite{Micromegas}, including all annihilation and coannihilation channels, the interference of gauge and Yukawa amplitudes and the physical muon mass. For charged initial states we include $s$-wave Coulomb factors~\cite{Cassel}. For the table and the figures we use analytic $s$- and $p$-wave cross sections, which reproduce the micrOMEGAs couplings within 1\%.

\paragraph{Solar neutrinos.} The capture rate follows from the standard treatment of inelastic scattering in the Sun~\cite{NWYcapture,Blennow:2018xwu}. We include the thermal motion of the nuclei and the elements from hydrogen to nickel in the B16-GS98 solar model~\cite{B16solar}, with charge distributions normalized to the measured rms radii~\cite{AngeliMarinova}. Elastic scattering contributes less than $10^{-3}$ of the capture rate. The annihilation coefficient is $C_A=\langle\sigma_{11}v\rangle/V_{\rm eff}$, where $V_{\rm eff}\simeq2.2\times10^{26}\,\mathrm{cm}^3\,(1\TeV/m)^{3/2}$ is the effective volume of a thermal distribution at the temperature of the solar core~\cite{NWYcapture}. The cross section is dominated by $\mu^+\mu^-$ pairs with an additional photon~\cite{Bringmann,Garny:2013ama} or $Z$ boson~\cite{Garny:2011ii} and is approximately
\begin{equation}
 \langle\sigma_{11}v\rangle\simeq\left(\frac72-\frac{\pi^2}{3}\right)\frac{\alpha g^4}{64\pi^2\cos^2\theta_W m^2}\;(\Delta_\eta\ll m),
 \label{eq:sigma11}
\end{equation}
with $\alpha\simeq1/137$. Loop-induced pairs of gauge bosons add about 2\%. The neutrino spectra of these channels are propagated with $\chi$ar$o\nu$~\cite{Charon} and folded with the effective area of IceCube. The signal ratio is $R_\odot=\Gamma_AW/(\Gamma_{90}^{WW}W_{WW})$, where $W$ is the number of detected events per annihilation and $\Gamma_{90}^{WW}$ is derived from the ten-year limit on the spin-dependent cross section~\cite{IceCube} with the capture formula of Ref.~\cite{JungmanCapture} and the assumption of equilibrium. At fixed $m$ the response $W/W_{WW}$ is practically independent of the other parameters. We calculate it for masses from 0.4 to $3\TeV$ and use the value at $3\TeV$ above. In this way $R_\odot=1$ corresponds to an annihilation rate of $1.1\times10^{20}\,\mathrm{s}^{-1}$ at $1\TeV$ and $1.0\times10^{20}\,\mathrm{s}^{-1}$ at $3\TeV$.

\bibliography{references}
\end{document}